\documentclass[aps,pre,reprint,superscriptaddress,amsmath,amssymb,nofootinbib,longbibliography]{revtex4-2}
\usepackage{graphicx,bm,microtype,float,xcolor}
\definecolor{ink}{RGB}{23,71,106}
\usepackage[colorlinks,allcolors=ink]{hyperref}
\newcommand{\nhat}{\hat{\bm n}}
\newcommand{\khat}{\hat{\bm k}}
\newcommand{\rayanglefig}{\ref{fig:rayangles}}
\begin{document}
\title{Reading and routing chemical waves with tissue order}
\author{Bennett C. Sessa}
\affiliation{Department of Physics, Brandeis University, Waltham, MA 02453, USA}
\author{Aparna Baskaran}
\affiliation{Department of Physics, Brandeis University, Waltham, MA 02453, USA}
\author{Hannah G. Yevick}
\email{yevick@brandeis.edu}
\affiliation{Department of Physics, Brandeis University, Waltham, MA 02453, USA}
\affiliation{Department of Biology, Brandeis University, Waltham, MA 02453, USA}
\begin{abstract}

Chemical waves relayed from cell to cell coordinate how tissues heal, migrate, and develop. Combining theory with numerical simulations, we show that nematic alignment in a cell monolayer can steer chemical waves in the same way as an optical medium steers light. The shape of the wavefront in turn records the alignment. In some aligned epithelial monolayers, where chemical messengers travel between cells through gap junctions, calcium waves travel about twice as fast across elongated cells as along them. We model tissues in which the nematic director and scalar order parameter vary in space. With uniform activation kinetics, local alignment sets a direction-dependent effective refractive index. Boundaries between misaligned domains refract rays, sometimes negatively; gradual changes in alignment guide waves along curved paths, as in a graded-index optical fiber; and isotropic patches act as lenses that focus or defocus waves. We also study the inverse problem and demonstrate how to infer cell alignment from wave arrival times. Once the speeds along and across the cells are known, one arrival-time map generally gives two possible cell axes, reflected about the front normal. A second wave resolves the ambiguity where the wavefronts cross obliquely. In simulations of uniform alignment and a smooth bend distortion, we recover the cell axes from two waves with median errors of a few degrees.
\end{abstract}
\maketitle
\section{Introduction}

Chemical waves coordinate collective cell behavior during morphogenesis, migration, and wound healing~\cite{Deneke2018,Stewart2019,Mitchell2022}. Calcium waves recruit immune cells to wounds~\cite{Razzell2013}, and waves of extracellular signal-regulated kinase (ERK) activity orient migration~\cite{Aoki2017} and protect the neighbors of dying cells~\cite{Gagliardi2021}. Propagation can occur by diffusion of a messenger released at a wound~\cite{Handly2017} or by cell-to-cell relay. During relay, each cell regenerates the signal for neighboring cells through gap junctions or short-range paracrine release~\cite{Leybaert2012}. We consider monolayers of elongated cells in which gap junctions provide the main route for signal relay.

Cell alignment can make wave propagation anisotropic. In uniformly aligned retinal pigment epithelial (RPE-1) monolayers, calcium waves initiated by linear wounds travel about twice as fast across elongated cells as along them~\cite{Winterstrain2026}. Waves from point wounds also propagate fastest across the cells [Fig.~\ref{fig:metric}(a)]. In a nematically ordered monolayer, cells align along a common local axis with no preference for either of its two directions. The axis can vary across a monolayer~\cite{Duclos2014,Duclos2018}. In epithelia, nematic order extends over many cells~\cite{ArmengolCollado2023}. Alignment changes abruptly at tissue boundaries~\cite{Ichikawa2026} and varies along strings between defects in endothelial layers~\cite{Ruider2025}. Nematic defects can localize extrusion in epithelia~\cite{Saw2017} and organize other cell monolayers~\cite{Kawaguchi2017,Duclos2017,Guillamat2022}. Cells also align radially around wounds and infected foci~\cite{Shindo2018,Hundsdorfer2025}. How variations in nematic order shape the paths and timing of chemical waves remains unclear.

If cell alignment guides chemical waves, a tissue could direct signals along specific paths even if channels, receptors, and enzymes were uniformly distributed. The link between alignment and wave propagation also raises the inverse question: how much can wave arrival times reveal about local cell alignment?

Cardiac electrophysiology, crystal optics, and seismology offer examples of how waves reveal the structures that guide them. In eikonal models of cardiac activation, arrival times are geodesic distances~\cite{YoungPanfilov2010}, and cardiac fiber directions have been estimated from activation maps~\cite{Roney2019,Grandits2021,RuizHerrera2022}. Rays can refract negatively at interfaces between rotated anisotropic media in crystal optics~\cite{Zhang2003}. In seismology, boundaries with faster media generate head waves~\cite{Cerveny2001}, and arrival-time gradients from multiple sources provide estimates of anisotropy~\cite{Lin2009}. We combine anisotropic reaction-diffusion theory and an optical description to predict signal propagation paths in epithelia and infer cell alignment.

We assume that activation kinetics are uniform and that transport is fastest across the cells and slowest along them. At boundaries between domains with different cell orientations, our model predicts that rays refract, sometimes negatively. Beyond a critical angle, propagation along the boundary generates a head wave. Bend and splay walls guide rays, while isotropic regions focus or defocus waves.

The shape and speed of a wavefront also reveal how cells are aligned. Once we know how fast waves travel along and across the cells, we can use arrival times to estimate the local cell orientation. A single wave generally leaves two possibilities: the cells can tilt clockwise or counterclockwise by the same angle relative to the wavefront. A second wave can distinguish the two wherever the wavefronts cross obliquely. In simulations of uniform alignment and a smooth bend distortion, we combine two arrival maps and assume that cell orientation varies smoothly across the tissue. We recover cell orientations with median errors of a few degrees.

\section{Model and optical description}
\begin{figure}[t]
\centering
\includegraphics[width=0.99\linewidth]{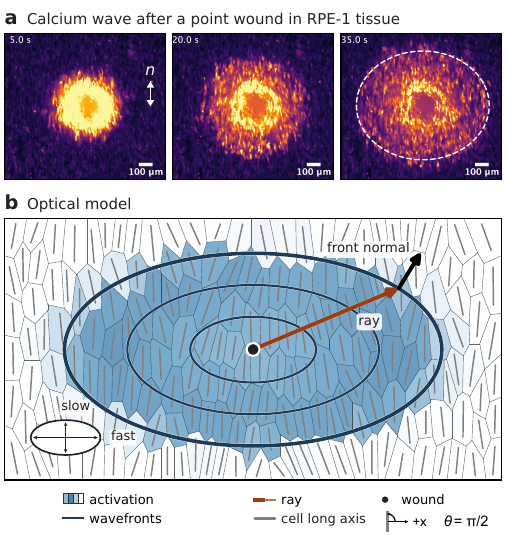}
\caption{\textbf{Cell alignment makes chemical wave propagation anisotropic.} (a)~Calcium waves spread faster across elongated epithelial cells than along them~\cite{Winterstrain2026}. Scale bars: 100~$\mu$m. (b)~A twofold speed difference produces elliptical wavefronts. Nematic alignment gives the tissue a direction-dependent effective refractive index. The ray (orange) tilts away from the front normal (black) toward the fast axis. The angle $\theta$ measures cell orientation from the horizontal.}
\label{fig:metric}
\end{figure}
\begin{figure*}[t]
\centering
\includegraphics[width=\linewidth]{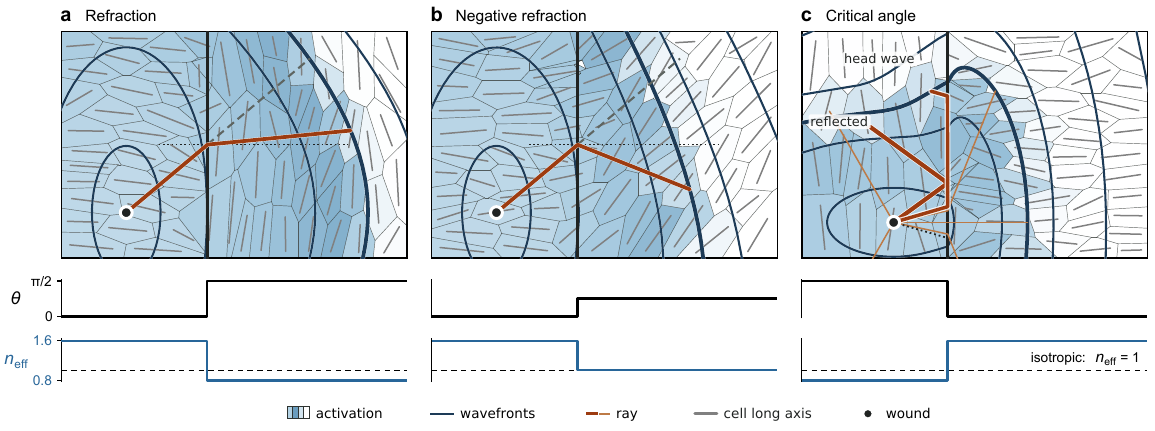}
\caption{\textbf{An abrupt change in cell alignment refracts rays.} (a)~The ray refracts toward the boundary normal (dotted). (b)~Rotating the cells on the right produces negative refraction: the ray crosses the normal even though the index remains positive. (c)~Only rays within the dotted wedge cross the boundary. A fast wave along the boundary sends a head wave into the slower tissue. Profiles show cell orientation $\theta$ and the effective index $n_{\mathrm{eff}}$ for horizontal propagation.}
\label{fig:refraction}
\end{figure*}

We model a chemical wave as a front of activation that spreads through the tissue by diffusion and local signal amplification. The activation level $u(\bm x,t)$ ranges from zero in inactive tissue to one in fully activated tissue. Its evolution follows the Kolmogorov--Petrovsky--Piskunov (KPP) reaction-diffusion equation
\begin{equation}
\partial_t u=\nabla\cdot[\bm D(\bm x)\nabla u]+ru(1-u),
\label{eq:rd}
\end{equation}
where the effective diffusion tensor $\bm D(\bm x)$ describes transport and $r>0$ is the spatially uniform growth rate. We solve the KPP equation on a regular square grid. The Voronoi cells in the figures illustrate local alignment and do not define the simulation grid. We assume that the principal axes of $\bm D$ lie along and across the cells. We write
\begin{equation}
\bm D(\bm x)=D_0\bm I+2D_2\bm Q(\bm x),
\label{eq:diffusion}
\end{equation}
where $\bm Q(\bm x)=S(\bm x)[\nhat(\bm x)\nhat(\bm x)^{\mathsf T}-\bm I/2]$ is the nematic tensor. The director $\nhat$ gives the local orientation of the cells' long axes, and the scalar order parameter $S\in[0,1]$ measures how closely the cells align. The constants $D_0$ and $D_2$ are the isotropic diffusivity and fully ordered nematic diffusivity, respectively. In isotropic tissue ($S=0$), $\bm Q$ vanishes and diffusion is equally fast in all directions. We assume full alignment ($S=1$) except in the region studied in Sec.~\ref{sec:caustics}.

\begin{samepage}
In locally uniform tissue, the speed of a planar wavefront depends on the diffusivity in the direction normal to the front. Let $\bm k$ be a nonzero vector pointing along the forward normal. With $\khat=\bm k/|\bm k|$, the KPP model gives the front speed~\cite{Fedotov2000}:
\begin{equation}
c(\bm x,\bm k)=2\sqrt{r\,\khat^{\mathsf T}\bm D(\bm x)\khat}.
\label{eq:speed}
\end{equation}
\end{samepage}

Equation~\eqref{eq:diffusion} gives the diffusivities along the cells, $D_\parallel=D_0+D_2S$, and across them, $D_\perp=D_0-D_2S$. In aligned RPE-1 monolayers, calcium waves initiated by linear wounds travel about twice as fast across the cells as along them~\cite{Winterstrain2026}. Waves from point wounds travel more slowly but also spread fastest across the cells [Fig.~\ref{fig:metric}(a)]. We therefore take the director $\nhat$ to be the slow axis and use the linear-wound measurements to set $c_\perp/c_\parallel=2$ in fully ordered tissue ($S=1$). Because the front speed scales with the square root of the diffusivity [Eq.~\eqref{eq:speed}], a twofold difference in speed requires a fourfold difference in diffusivity: $D_\perp=4D_\parallel$, so $D_2=-0.6D_0$.

We define the effective refractive index as the ratio of the isotropic speed $c_0=2\sqrt{rD_0}$ to the local front speed: $n_{\mathrm{eff}}(\bm x,\varphi)=c_0/c(\bm x,\bm k)$. A higher index means a slower front. Let $\theta(\bm x)$ be the angle of the nematic director and $\varphi$ the angle of the front normal, both measured from the positive $x$ axis. Substituting $\khat=(\cos\varphi,\sin\varphi)^{\mathsf T}$ into Eq.~\eqref{eq:speed} gives
\begin{equation}
n_{\mathrm{eff}}(\bm x,\varphi)
=\bigl[1+(D_2/D_0)S(\bm x)\cos 2(\varphi-\theta(\bm x))\bigr]^{-1/2}.
\label{eq:index}
\end{equation}
The index depends on the scalar order parameter $S$ and the angle between the front normal and the director. In isotropic tissue ($S=0$), the index equals one in every direction. For $S>0$, the index is highest along the cells and lowest across them.

Let $T(\bm x)$ be the time when the wave first reaches position $\bm x$. At time $t$, the wavefront consists of all points where $T(\bm x)=t$. Wherever $\nabla T$ exists and is nonzero, the gradient points normal to the front in the direction of propagation, so $\khat=\nabla T/|\nabla T|$ and $\varphi=\arg\nabla T$. We consider the geometric optics limit, in which the width of the activation front vanishes while its propagation speed remains finite. In regions of smoothly varying alignment, each segment of the front advances along its normal at the local planar speed $c$. The front travels a distance $c\,dt$ in time $dt$, so $|\nabla T|=1/c$. Expressing $c$ in terms of the refractive index gives the eikonal equation~\cite{Freidlin1985,EvansSouganidis1989,TysonKeener1988,ColliFranzone1990,Keener1991,Dierckx2011}:
\begin{equation}
|\nabla T|=n_{\mathrm{eff}}(\bm x,\varphi)/c_0
\qquad\text{(wavefront geometry)}.
\label{eq:eikonal}
\end{equation}
The index depends on the direction of $\nabla T$ as well as on position. Substituting Eq.~\eqref{eq:speed} gives the equivalent tensor form $4r\,(\nabla T)^{\mathsf T}\bm D(\bm x)\nabla T=1$.

Wavefronts mark equal arrival times. Rays trace possible paths from the source. With the slowness vector $\bm k=\nabla T$, we define the Hamiltonian $H(\bm x,\bm k)=c(\bm x,\bm k)\,|\bm k|$. Equation~\eqref{eq:eikonal} gives $H=1$, so Hamilton's equations $\dot{\bm x}=\partial H/\partial\bm k$ and $\dot{\bm k}=-\partial H/\partial\bm x$ give
\begingroup\small
\begin{equation}
\dot{\bm x}=4r\,\bm D(\bm x)\bm k,\quad
\dot{\bm k}=-2r\,\nabla_{\bm x}(\bm k^{\mathsf T}\bm D(\bm x)\bm k)
\quad\text{(ray trajectories)}.
\label{eq:rays}
\end{equation}
\endgroup
In anisotropic tissue, rays follow $\bm D\bm k$, not necessarily the front normal. The spatial gradient in Eq.~\eqref{eq:rays} acts on $\bm D(\bm x)$ at fixed $\bm k$.

Several rays can reach the same point at different times. By Fermat's principle, the first arrival time $T$ is the shortest travel time from the source~\cite{Steinbock1995}. Equation~\eqref{eq:eikonal} defines a Riemannian metric for travel time, and the rays of Eq.~\eqref{eq:rays} are its geodesics.

Along a ray, Eq.~\eqref{eq:rays} gives $\bm k=(4r\bm D)^{-1}\dot{\bm x}$. Substitution into Eq.~\eqref{eq:eikonal} yields $\dot{\bm x}^{\mathsf T}(4r\bm D)^{-1}\dot{\bm x}=1$. Integrating the time $ds$ for each displacement $d\bm x$ along a path gives its travel time. The minimum over all paths is
\begin{equation}
T(\bm x)=\min_{\gamma}\int_{\gamma}ds,\qquad
ds^2=d\bm x^{\mathsf T}\,[4r\bm D(\bm x)]^{-1}\,d\bm x,
\label{eq:metric}
\end{equation}
where $\gamma$ denotes a path from the source to $\bm x$. In uniformly aligned tissue, waves travel faster across the cells than along them. A point source therefore produces an elliptical front with aspect ratio $c_\perp/c_\parallel$. Rays tilt toward the fast axis relative to the front normal [Fig.~\ref{fig:metric}(b)].

\begin{figure*}[t]
\centering
\includegraphics[width=\textwidth]{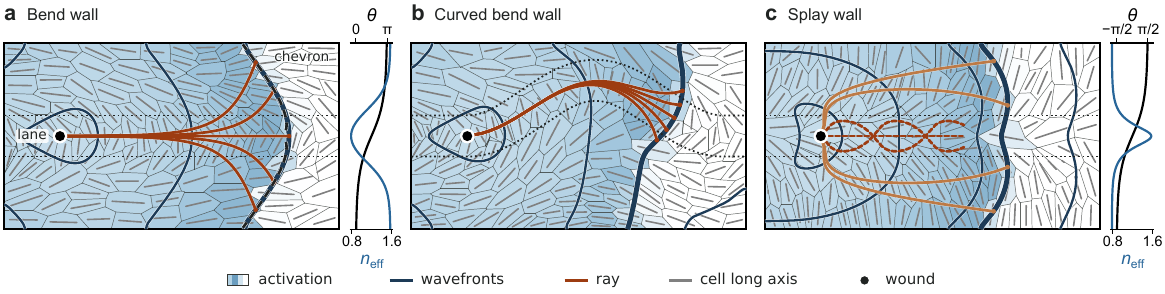}

\caption{\textbf{Gradual changes in alignment guide waves as in graded-index optics.} (a)~In a bend wall, the refractive index is lowest at the center. The fast central wave leaves a V-shaped wake. (b)~The wave follows the fast lane around a curve. (c)~In a splay wall, the index peaks at the center. Rays oscillate about the center, but the wave arrives first via the faster flanks. Side profiles show cell orientation and the index for propagation along the lane.}
\label{fig:lanes}

\end{figure*}
\section{Results and discussion}

\subsection{Boundaries refract rays and generate head waves}
Cell alignment can change abruptly where tissues meet~\cite{Ichikawa2026} or at boundaries between domains in endothelial layers~\cite{Ruider2025}. How a wave crosses a boundary could determine which cells respond first. Consider a straight boundary between two uniformly aligned domains. At a sharp boundary, the eikonal equation applies separately in each domain. The arrival time $T$ is continuous across the boundary, so its derivative along the boundary is the same on both sides. This derivative is the tangential component of the slowness vector $\bm k=\nabla T$. We measure the signed angles $\beta_1$ and $\beta_2$ of the incident and transmitted front normals from the boundary normal pointing into the second domain. Since $\bm k=[n_{\mathrm{eff}}(\bm x,\varphi)/c_0]\khat$, conservation of tangential slowness gives Snell's law:
\begin{equation}
n_{\mathrm{eff},1}(\varphi_1)\sin\beta_1
=n_{\mathrm{eff},2}(\varphi_2)\sin\beta_2.
\label{eq:snell}
\end{equation}
On each side $j$, we evaluate $n_{\mathrm{eff},j}$ at the boundary using the angle $\varphi_j$ of the front normal measured from the fixed $x$ axis. In isotropic media, the index is independent of direction, and chemical waves obey the familiar form of Snell's law~\cite{Zhabotinsky1993}. In anisotropic tissue, rays follow $\bm D\bm k$, so the ray angles in Supplementary Fig.~\rayanglefig{} can differ from the front-normal angles in Eq.~\eqref{eq:snell}. Transmitted rays bend toward the fast axis of the second domain (Fig.~\ref{fig:refraction}). For $c_\perp/c_\parallel=2$, Snell's law predicts three distinct regimes (Supplementary Information~\cite{SM}, Sec.~S1.1).

\begin{samepage}
\textit{Refraction.} In Fig.~\ref{fig:refraction}(a), the fast axis rotates from parallel to the boundary on the left to perpendicular on the right. The right domain therefore has a lower index for propagation across the boundary and a higher index for propagation along it. Rays incident at widely different angles bend toward the boundary normal and emerge nearly parallel.
\par\end{samepage}

\textit{Negative refraction.} When the fast axis rotates by $\pi/4$ across the boundary, rays can enter at a positive angle and emerge at a negative angle [Fig.~\ref{fig:refraction}(b)]. Over a broad range of incident angles, both segments of the ray lie on the same side of the boundary normal. Negative refraction of rays requires neither negative diffusion nor a negative index. The front normal, by contrast, retains the sign of its angle because tangential slowness is conserved [Eq.~\eqref{eq:snell}].

\textit{Critical angle and head wave.} Reversing the domains in Fig.~\ref{fig:refraction}(a) makes propagation faster along the boundary and slower across it on the far side. Only rays incident within a narrow angle of the boundary normal cross [Fig.~\ref{fig:refraction}(c)]. At larger angles, rays reflect but never arrive first because the direct wave reaches the near side sooner. The signal travels along the far side of the boundary and generates a head wave on the near side. Far along the boundary, the head wave arrives in about half the time of the direct wave.

\begin{figure}[t]
\centering
\includegraphics[width=0.91\linewidth]{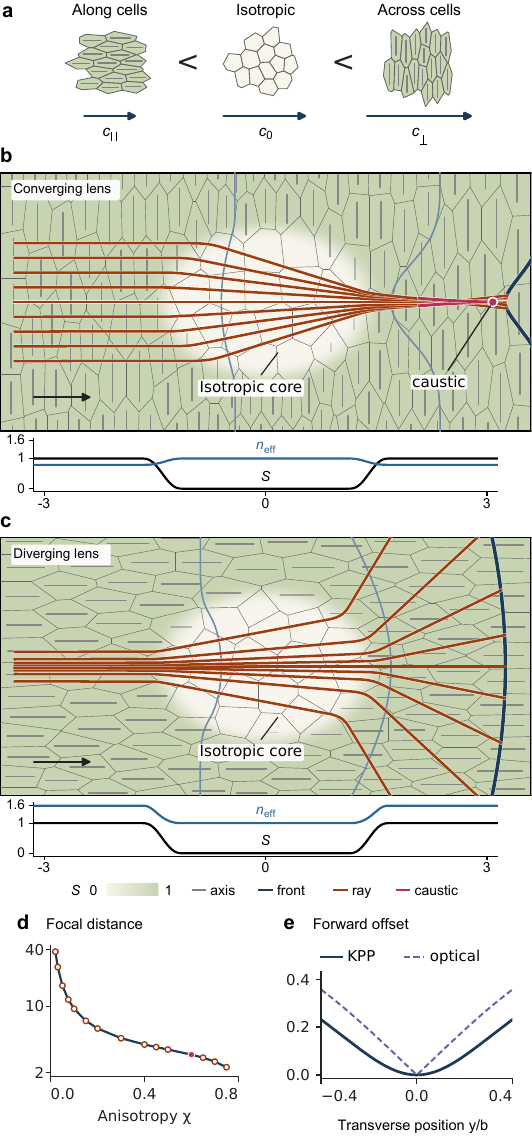}

\caption{\textbf{Isotropic patches can focus or defocus waves.} (a)~The isotropic speed lies between the two speeds in aligned tissue. Rotating the surrounding cells turns a converging lens (b) into a diverging lens (c). Profiles show nematic order (black) and refractive index (blue). (d)~Increasing anisotropy $\chi=-D_2/D_0$ shortens the focal distance. The filled circle marks panel~(b) ($\chi=0.6$). (e)~The reaction--diffusion model rounds off the corner in the optical front. Lengths are in units of the patch's transverse semiaxis $b$.}
\label{fig:caustics}
\end{figure}
\subsection{Bend and splay walls guide rays}
Cell alignment also varies smoothly along strings between defects in endothelial layers~\cite{Ruider2025} and across confined strips of spindle-shaped cells~\cite{Duclos2018}. As the cell axes rotate, the refractive index changes gradually and the rays bend. Across a bend wall, the cell axes rotate through half a turn. They lie parallel to the wall in both flanks and perpendicular to it at the center. The index for propagation along the wall is lowest at the center, where the local propagation speed is greatest [Fig.~\ref{fig:lanes}(a,b)].

The earliest arrivals follow the fast center of the wall even around a bend [Fig.~\ref{fig:lanes}(b)]. The wall does not confine the wave. Activation spreads into the slower flanks, forming a V-shaped wake [Fig.~\ref{fig:lanes}(a)].

In a splay wall, the cells' long axes lie parallel to the wall at the center and perpendicular to it in the flanks. The core now has a high refractive index and a low wave speed. Some rays launched along the core oscillate about the wall center [Fig.~\ref{fig:lanes}(c)]. Activation reaches the core sooner through the faster flanks than along the oscillating rays.

\begin{figure*}[t]
\centering
\includegraphics[width=\textwidth]{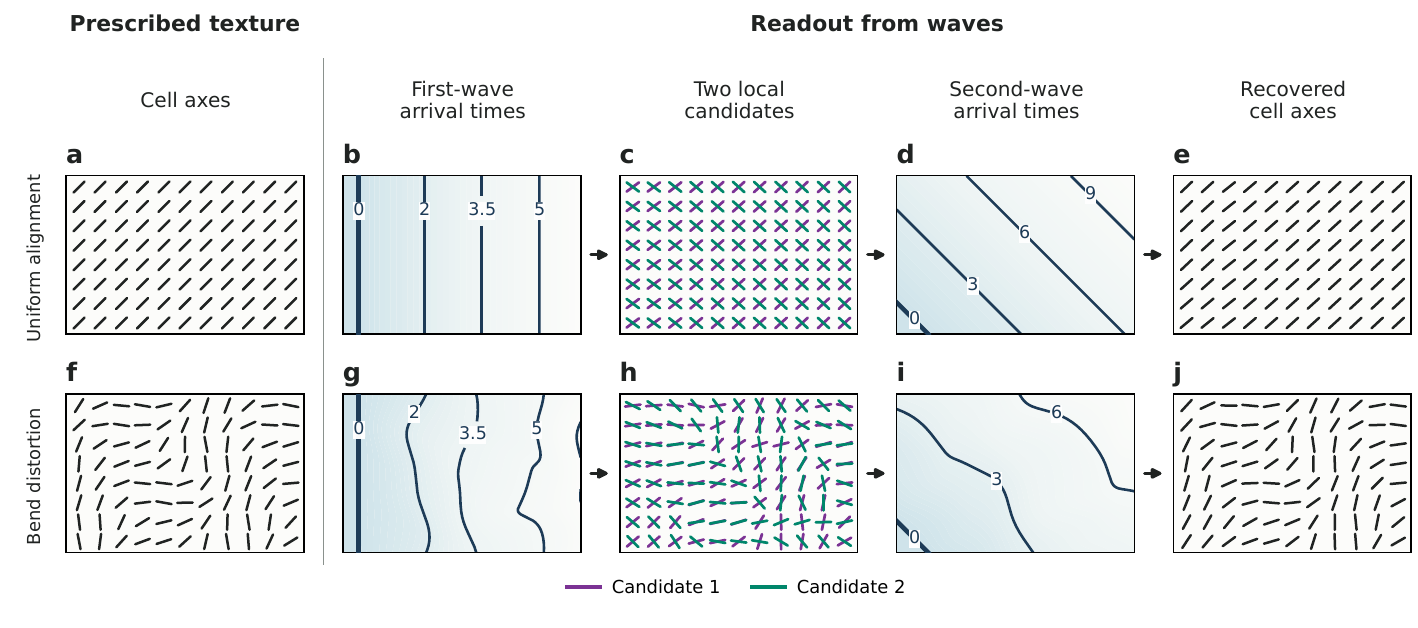}
\caption{\textbf{Two waves reveal cell alignment.} A single simulated wave (b,g) cannot distinguish two cell orientations (violet and green, c,h) reflected about the wavefront normal. A second wave approaching at an angle (d,i) breaks the symmetry. Compare the recovered axes (e,j) with the original axes (a,f) for uniform alignment (top) and a bend (bottom).}
\label{fig:inverse}
\end{figure*}
\subsection{Isotropic regions focus or defocus waves}
\label{sec:caustics}
At boundaries and across walls, cell orientation changes while local order remains high. In a disordered region, local order can vanish. We model a disordered epithelial region with an isotropic core and a smooth transition to aligned surrounding tissue. We assume the same mean diffusivity $D_0$ in the core and the background, although randomly oriented cells could have a different mean diffusivity. With $D_0$, $D_2=-0.6D_0$, and $r$ held fixed, the anisotropic contribution $2D_2\bm Q$ varies smoothly from zero in the core to the fully ordered background value ($S=1$). The isotropic speed lies between the along-cell and across-cell speeds [Fig.~\ref{fig:caustics}(a)]. With background cell axes perpendicular to the propagation direction, rays converge after crossing the isotropic region [Fig.~\ref{fig:caustics}(b)]. With background cell axes parallel to the propagation direction, rays diverge [Fig.~\ref{fig:caustics}(c)]. Contours of constant $S$ are ellipses elongated by a factor of 1.4 along the direction of propagation~\cite{SM}.

In the focusing orientation, rays form a caustic with a cusp about $3b$ from the region center, where $b$ is the half-height of the $S=1/2$ contour. The focal distance varies with the background anisotropy [Fig.~\ref{fig:caustics}(d)]. Although the order varies smoothly, the optical front forms a corner where two symmetric off-axis paths reach the axis at the same time. The KPP front rounds off the corner [Fig.~\ref{fig:caustics}(e)].

\subsection{Inferring alignment from wave arrival times}
We now ask how much wavefront geometry reveals about cell alignment. Consider fully ordered tissue ($S=1$) with calibrated $D_0$, $D_2\ne0$, and uniform rate $r$, or equivalently known speeds along and across the cells. Calibration fixes both the speed scale and the effective anisotropy, leaving only the director angle $\theta(\bm x)$ unknown. Tracking the front in successive images gives the arrival time $T$ at each point. The gradient of $T$ gives the local front-normal angle $\varphi=\arg\nabla T$ and observed normal speed $c_{\mathrm{obs}}=1/|\nabla T|$. Inverting Eq.~\eqref{eq:speed} for the director angle gives two candidates,
\begin{equation}
\theta_\pm=\varphi\pm\frac{1}{2}\arccos\!\left[\frac{c_{\mathrm{obs}}^{\,2}/(4r)-D_0}{D_2}\right]\pmod{\pi}.
 \label{eq:inverse}
\end{equation}
A solution exists only if the observed speed lies between the calibrated slow and fast speeds, so the argument of the arccosine lies between $-1$ and $1$. The two candidates are reflected about the front normal and coincide only when the cells lie along or across the front normal. The sign $D_2<0$ identifies the director as the slow axis but does not distinguish the reflected candidates.

\begingroup\clubpenalty=10000
When a wave travels near either principal speed, a small error in speed can cause a large error in the inferred orientation. To test sensitivity to calibration, we shifted one or both calibrated speeds by 5\% in uniform tissue. Where a solution existed, the median shift in orientation was at most a few degrees. Underestimating the fast speed or overestimating the slow speed left some front orientations without a solution~\cite{SM}.

\endgroup
A single wave cannot distinguish the two candidate axes locally. Across the tissue, the director field must be consistent with the source, boundaries, and allowed patterns of alignment. Such constraints can rule out one orientation, but not always. For example, in uniformly aligned tissue, reflecting every cell axis about the normal to a plane wave leaves the entire arrival map unchanged~\cite{SM}.

We test the reconstruction in uniformly aligned tissue and in tissue with a smooth bend [Fig.~\ref{fig:inverse}]. Confined, tilted cell layers~\cite{Duclos2018} and bent cell alignment~\cite{Ruider2025} motivate the test textures. Both textures are smooth, fully ordered ($S=1$), and free of defects. The fixed-order model excludes defect cores, where order vanishes. We do not test reconstruction at boundaries or across walls. We launch a KPP wave from an active half-plane. The first arrival map yields a pair of local candidate axes at about four fifths of the displayed points in uniform tissue and two thirds in the bend [Fig.~\ref{fig:inverse}(c,h)]. At the remaining points, we smoothly extend both candidate fields from neighboring estimates without choosing a branch~\cite{SM}.

A second wave can distinguish the two axes wherever the local front normals are neither parallel nor perpendicular. To launch a second wave in the same tissue, we tilt the initial activation boundary by $\pi/4$ [Fig.~\ref{fig:inverse}(d,i)], producing oblique front crossings where the candidate speed predictions differ~\cite{SM}. Applying the same speed calibration to both waves requires the tissue to recover fully between activations without changing alignment. We assume both conditions in the simulations; a two-wave experiment would need to verify both.

We fit both arrival maps simultaneously to estimate the director at each point [Fig.~\ref{fig:inverse}(e,j)], balancing agreement with the measured wave speeds against spatial variations in cell orientation. The smoothness penalty increases with the angle between neighboring cell axes. Where neither wave provides a usable measurement, the estimate depends on neighboring orientations through the penalty alone. $D_0$, $D_2$, and $r$ remain fixed~\cite{SM}.

We measure reconstruction error as the smaller angle between the recovered and prescribed cell axes. In both simulations, the median error across the displayed region is a few degrees. The 90th-percentile error is about twice as large in the bend as in uniform tissue. The largest errors occur near the initial activation boundaries. When neither wave constrains the estimate in the bend, the median error rises to tens of degrees~\cite{SM}.

\section{Computational methods}

We compute wave arrival times in two ways: by tracing the fastest paths through the tissue and by solving the KPP equation numerically. Figures~\ref{fig:metric}(b), \ref{fig:refraction}, and \ref{fig:lanes} show optical arrival times---shortest-path travel times in the metric of Eq.~\eqref{eq:metric}---and rays from Eq.~\eqref{eq:rays}. Shading illustrates activation, not the simulated concentration. We use the KPP simulations to test the optical prediction for the front shape in Fig.~\ref{fig:caustics}(e) and to generate arrival maps for the reconstruction in Fig.~\ref{fig:inverse}. We discretize diffusion on a square grid using a conservative graph Laplacian with nonnegative link weights and impose no-flux boundary conditions. We record when $u$ first reaches $1/2$ by interpolating linearly between time steps. The tissue remains fixed during each wave's transit, and the growth rate is spatially uniform.

For the uniform-alignment and bend-distortion examples in Fig.~\ref{fig:inverse}, we use $D_0=0.025$, $D_2=-0.015$, and $r=10$. We use a grid spacing of $0.01$ and place the sheet boundaries outside the displayed window. Each activation starts with a prescribed active half-plane; the rest of the sheet is inactive. For the second wave, we tilt the initial activation boundary by $\pi/4$ relative to the first. We add Gaussian timing noise to both simulated arrival maps and estimate local gradients with Gaussian derivative filters. We estimate only the director field. To choose the smoothness penalty, we exclude three square regions from the fit in both maps and compare predicted front speeds with speeds estimated from the arrival-time gradients in those regions. We then refit the director field using all available data. Full discretization, filtering, and validation details are in the Supplementary Information. All waves in Figs.~\ref{fig:metric}(b)--\ref{fig:inverse} are computed from the model. The only experimental data are the published frames in Fig.~\ref{fig:metric}(a).

\section{Conclusions}

Cell alignment can change where a chemical signal arrives first even when activation kinetics are uniform. In a tissue with a broadly distributed gap-junction relay, architecture could steer signals without separately localizing channels, receptors, or enzymes along each path. An aligned extracellular matrix can orient cells~\cite{Tamiello2016} and could maintain a preferred route between successive signals. In the model studied here, spatial patterns of nematic order produce refraction at boundaries, guiding along graded lanes, and focusing or defocusing by isotropic patches. Micropatterned and photoaligned substrates~\cite{Guillamat2022,Endresen2021,Turiv2020} provide a way to test these predictions, for example with RPE-1 monolayers, where wave speeds along and across aligned cells have been measured~\cite{Winterstrain2026}. One could impose a pattern of alignment, independently measure wave speeds in uniformly aligned tissue, and compare the observed arrival map with the predicted routes. The comparison would test whether the speeds measured in uniformly aligned cells predict propagation through more complex patterns of alignment.

Our optical description builds on work in cardiac electrophysiology, crystal optics, and seismology~\cite{BornWolf1999,Cerveny2001}. Experiments show anisotropic spreading in aligned cardiac tissue and changes in propagation speed caused by fiber curvature~\cite{Bursac2007,Bourgeois2009}. Electrophysiological metrics describe activation times as geodesic distances~\cite{YoungPanfilov2010}, following related geometric descriptions of scroll-wave filaments~\cite{Wellner2002,Verschelde2007}. Earlier work also considered geodesic focusing and lensing~\cite{DierckxThesis2010}, and predicted and simulated the refraction of scroll-wave filaments~\cite{Zemlin2015}. Filament refraction differs from refraction of a traveling activation front.

Cardiac tissue and RPE-1 monolayers differ in the direction of fastest propagation. Calcium waves in aligned RPE-1 monolayers travel fastest across the cells~\cite{Winterstrain2026}. With uniformly distributed gap junctions of equal conductance, cell shape determines the anisotropy of junctional coupling: elongated cells share more junctions along their sides than at their ends (Sec.~S1). We use the measured wave speeds to set the principal diffusivities. In cardiac tissue, electrical activation travels fastest along the myofibers, and gap junctions concentrate at the cell ends~\cite{Litchenberg2000}. In cardiac cells, the effective diffusion tensor must account for both cell alignment and the anisotropic distribution of gap junctions.

Researchers have also inferred anisotropy from arrival times in cardiac electrophysiology~\cite{Roney2019,Grandits2021,RuizHerrera2022} and in seismic eikonal tomography~\cite{Lin2009}. Here we consider a calibrated two-dimensional epithelial model with $S=1$: the principal speeds are measured independently in uniform tissue, as in the RPE-1 experiments~\cite{Winterstrain2026}, and only the local cell axis is inferred. Because the KPP model describes activation but not recovery, we assume that the tissue fully recovers before the second wave. By fixing the speeds, we can identify the two orientations consistent with one wave and determine when a second wave distinguishes them. Two waves whose local normals are neither parallel nor perpendicular can, with calibrated $D_0$ and $r$, also determine $D_2$. Three independent local front directions determine the full local speed tensor $4r\bm D$, not $r$ and $\bm D$ separately~\cite{SM}. A second wave and a spatial smoothness assumption recover the axes in smooth, defect-free simulated textures with median errors of a few degrees, although they do not prove uniqueness. Changes in coupling or activation kinetics can mimic changes in orientation in a single arrival map.\par Nematic order shapes both the path of a chemical wave and the time at which the wave reaches each cell. Even with uniform activation kinetics, changes in cell alignment can refract, guide, or focus waves. Conversely, when the speeds along and across cells are known, the arrival times of two waves can reveal how cells align across a tissue.

\section*{Conflicts of interest} There are no conflicts to declare.\par\section*{Data availability}
The synthetic arrival maps, orientation fields, and scripts that produce Figs.~\ref{fig:metric}(b)--\ref{fig:inverse} are available from the authors upon reasonable request. The experimental images in Fig.~\ref{fig:metric}(a) were adapted from Video S3 of Winterstrain \textit{et al.}~\cite{Winterstrain2026}. Numerical methods and reconstruction errors are given in the Supplementary Information.

\section*{Acknowledgements}
Research reported in this publication was supported by the National Institute of General Medical Sciences of the National Institutes of Health under award number R00GM136915. We thank Michael Norton and Annemarie Winterstrain for discussions.

\clearpage
\bibliography{refs,cardiac_additions}
\onecolumngrid
\clearpage
\raggedbottom
\pdfbookmark[0]{Supplementary Information}{supplement}
\section*{Supplementary Information}
\setcounter{equation}{0}
\renewcommand{\theequation}{S\arabic{equation}}
\renewcommand{\theHequation}{supplement.\arabic{equation}}
\setcounter{figure}{0}
\renewcommand{\thefigure}{S\arabic{figure}}
\renewcommand{\theHfigure}{supplement.\arabic{figure}}
\setcounter{section}{0}
\makeatletter\renewcommand{\p@subsection}{}\makeatother
\renewcommand{\thesubsection}{\thesection.\arabic{subsection}}
\renewcommand{\thesection}{S\arabic{section}}
\renewcommand{\theHsection}{supplement.\arabic{section}}
\renewcommand{\theHsubsection}{supplement.\arabic{section}.\arabic{subsection}}

\section{Forward calculations}

\paragraph{Numerics.}
In all simulations of Eq.~\eqref{eq:rd}, we discretize diffusion on a square grid with a positive,
conservative graph Laplacian and impose no-flux boundary conditions. With
$|D_2|/D_0=0.6$ all link weights are nonnegative, so $u$ stays in $[0,1]$,
up to roundoff, without clipping. We locate the first crossing of $u=1/2$ by linear interpolation
between time steps. For the optical arrival maps in
Figs.~\ref{fig:metric}--\ref{fig:lanes}, we integrate the metric of
Eq.~\eqref{eq:metric} along grid edges and find the paths with the shortest travel
times. For Fig.~\ref{fig:caustics}, we trace continuous rays (Sec.~\ref{sec:lens}).
Shading in Figs.~\ref{fig:metric}(b), \ref{fig:refraction}, and
\ref{fig:lanes} is a qualitative display of activation, not a solution of
Eq.~\eqref{eq:rd}. Figure~\ref{fig:metric}(a) shows frames from Video S3 of Winterstrain
\textit{et al.}~\cite{Winterstrain2026} with annotations, including a hand-drawn oval.
In Fig.~\ref{fig:lanes}, the cell axes rotate by $\pi$ across a wall of half-width
$\sigma=10\sqrt{D_0/r}$. Dotted lines mark the $\pi/4$ orientations.
The arrival maps in Fig.~\ref{fig:inverse} span $6\times4$ length units with $c_0=1$.
The zero contour marks the initial activation boundary.

\paragraph{Validity of the optical limit.}
In locally uniform tissue, a KPP front with normal $\khat$ has speed
$c(\bm x,\bm k)=2\sqrt{rD_{kk}}$ and leading-edge length
$\ell(\bm x,\varphi)=\sqrt{D_{kk}/r}$, where $D_{kk}=\khat^{\mathsf T}\bm D(\bm x)\khat$ and $\khat=\bm k/|\bm k|=(\cos\varphi,\sin\varphi)^{\mathsf T}$. In the geometric optics limit, $\ell$ vanishes while the front speed remains finite. The eikonal
description~\cite{Freidlin1985,EvansSouganidis1989} applies in smoothly varying tissue when $\ell$ is small compared with the texture scale
and the front's radius of curvature. At sharp boundaries, we solve the eikonal equation in each domain and match arrival times across the boundary (Sec.~\ref{sec:refraction}). The KPP simulations retain the effects of front curvature, startup
transients, and finite texture widths. A continuum description also requires the front to span several
cells, giving the scale separation in smooth regions: cell size $\ll\ell\ll$ texture scale. The
cells drawn in Figs.~\ref{fig:metric}--\ref{fig:caustics} illustrate the
alignment. They are not the simulation grid and are not drawn to scale
relative to the isotropic leading-edge length $\ell_f=\sqrt{D_0/r}$. For bistable kinetics $ru(1-u)(u-a)$ with $0<a<1/2$ the
planar speed is $(1-2a)\sqrt{rD_{kk}/2}$, again proportional to
$\sqrt{D_{kk}}$, so the same ray geometry follows after a uniform speed
calibration. Unlike KPP fronts, bistable fronts can fail to propagate where
they are strongly curved or expand abruptly. If $r$ varies in space, we would need a separate
front-selection analysis. In Eq.~\eqref{eq:rays}, the spatial gradient acts only on $\bm D(\bm x)$:
$\dot k_i=-2r\sum_{j,\ell=1}^2 k_j(\partial D_{j\ell}/\partial x_i)k_\ell$ for $i=1,2$.
The ray velocity $\dot{\bm x}=4r\bm D\bm k$ need not be parallel to the front normal $\khat$.
Negative refraction in Fig.~\ref{fig:refraction}(b) refers to ray angles.

\paragraph{Coupling and cell shape.}
Consider rectangular cells of length $L$ and width $W$.
Let $g_{\mathrm{side}}$ and $g_{\mathrm{end}}$ denote
the junctional conductance per unit contact length
along the sides and at the ends, respectively.
The ratio of side-to-side to end-to-end conductance is
$G_{\mathrm{side}}/G_{\mathrm{end}}=(g_{\mathrm{side}}/g_{\mathrm{end}})(L/W)$.
For uniform junction density and equal conductance per junction,
the ratio reduces to the cell aspect ratio $L/W$.

\subsection{Refraction at a sharp boundary (Fig.~\ref{fig:refraction})}
\label{sec:refraction}

\begin{figure}[H]
\centering
\begin{minipage}[c]{0.35\linewidth}
\includegraphics[width=\linewidth]{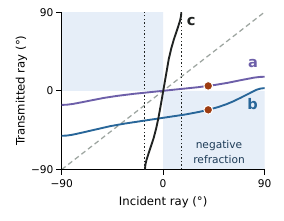}
\end{minipage}\hfill
\begin{minipage}[c]{0.605\linewidth}

\caption{\textbf{How far does a ray bend?} Curves a--c correspond to Fig.~\ref{fig:refraction}(a--c). Dots on curves a and b mark the rays highlighted in Fig.~\ref{fig:refraction}(a,b). Angles are measured from the boundary normal. The diagonal denotes no bending, and shading marks negative refraction. Curve~c ends at the critical angles for transmission.}
\label{fig:rayangles}
\end{minipage}
\end{figure}

Consider a ray crossing the boundary $x=0$ from medium 1 ($x<0$) into
medium 2. Write $\bm A_j=4r\bm D_j$. By Eqs.~\eqref{eq:eikonal} and
\eqref{eq:rays}, a ray traveling in direction $\hat{\bm v}$ has slowness vector
$\bm k=\bm A^{-1}\hat{\bm v}/(\hat{\bm v}^{\mathsf T}\bm A^{-1}\hat{\bm v})^{1/2}$.
An incident ray at angle $\alpha_1$ to the normal therefore fixes the
tangential slowness $p=k_y$, which remains constant across the
boundary by Eq.~\eqref{eq:snell}. In medium 2, the equivalent tensor form of Eq.~\eqref{eq:eikonal} is quadratic in $k_{2x}$, and
the two roots give rays with $\dot x=\pm\Delta^{1/2}$, where
\begin{equation}
 \Delta=A_{xx}-p^2\det\bm A_2
 \label{eq:refraction-disc}
\end{equation}
and $A_{xx}$, $A_{xy}$ are entries of $\bm A_2$. For the transmitted ray, we choose the
root with positive velocity normal to the boundary,
\begin{equation}
 k_{2x}=\frac{\Delta^{1/2}-A_{xy}\,p}{A_{xx}},\qquad
 \dot{\bm x}_2=\bm A_2\bm k_2,
 \label{eq:refraction-root}
\end{equation}
and its angle $\alpha_2=\arg\dot{\bm x}_2$ gives the curves in
Fig.~\ref{fig:rayangles}. For $|p|>p_c=(A_{xx}/\det\bm A_2)^{1/2}$ there is
no transmitted ray. At the critical angle, the ray travels along the boundary in
medium 2 at speed $1/p_c$ and generates a head wave in medium 1. Supercritical rays are reflected, but in
uniform medium 1 a reflected path is never shorter than the direct one, so
they carry no first-arrival signal. Snell's law and the head wave follow from
minimizing travel time over paths that cross the boundary, so they hold at a
sharp boundary once the front is thin compared with its distance from the
boundary. Within about one front width of the boundary, the KPP front departs
from the optical prediction.

For $c_\perp/c_\parallel=2$ and speeds in units of $c_0$, the eigenvalues of $\bm A_j$ are $0.4$ and $1.6$, so $\det\bm A_j=0.64$. In all three panels of Fig.~\ref{fig:refraction}, $\bm A_1=\operatorname{diag}(A_{1,xx},A_{1,yy})$. Writing $t=\tan\alpha_1$ and substituting the incident direction into the slowness vector above gives $p=t/\sqrt{A_{1,yy}^2/A_{1,xx}+A_{1,yy}t^2}$. Equation~\eqref{eq:refraction-root} gives the tangential velocity $\dot y_2=(A_{xy}\sqrt{\Delta}+0.64p)/A_{xx}$.\par
(a) Here $(A_{1,xx},A_{1,yy})=(0.4,1.6)$ and $\bm A_2=\operatorname{diag}(1.6,0.4)$. Since $|p|\le 1/\sqrt{1.6}$, we have $|\tan\alpha_2|=0.4|p|/\sqrt{1.6-0.64p^2}\le 1/\sqrt{12}$. Every ray crosses because the largest incident $|p|$,
$0.79$, is below $p_c=1.58$, and transmitted rays lie within $16.1^\circ$ of the
normal. \par (b) The incident medium is unchanged. Rotating the long axes on the right to $45^\circ$ gives $A_{xx}=A_{yy}=1$ and $A_{xy}=-0.6$. Setting $\dot y_2=-0.6\sqrt{1-0.64p^2}+0.64p=0$ gives $p=3/4$, or $t=6$. Hence
$\dot y_2<0$ whenever $0<p<3/4$, so rays incident at
$0<\alpha_1<80.5^\circ$ cross the normal. Rays incident from the other side
refract normally, and none is reflected ($p_c=1.25$). \par (c) Reversing the domains in (a) gives $(A_{1,xx},A_{1,yy})=(1.6,0.4)$ and $p^2=t^2/(0.1+0.4t^2)$. Crossing requires $\Delta=0.4-0.64p^2>0$, or $t^2<1/12$. At equality the ray travels along the boundary. The critical slowness is $p_c=0.79$, so rays cross only within
$\arcsin(1/\sqrt{13})=16.1^\circ$ of the normal. Along the boundary, the ray
speed is $1.26c_0$ on the far side and $0.63c_0$ on the near side. Far along
the boundary, the head wave therefore arrives in about half the time of the direct wave. For a
source one unit from the boundary, the ratio of head-wave to direct-wave arrival times is $0.52$
at a distance of twenty units along the boundary. A direct minimization of travel time over the crossing
point (Fermat's principle) reproduces these transmitted angles to within
$10^{-5}$ degrees.

\subsection{Isotropic regions (Fig.~\ref{fig:caustics})}
\label{sec:lens}

Let $\rho=[(x/a)^2+(y/b)^2]^{1/2}$ with $a=1.4b$, and
$z=(\rho-1)/\delta+1/2$ with $\delta=0.4$. We prescribe the scalar order parameter as
\begin{equation}
 S(\rho)=\begin{cases}
 0,&z\leq0,\\
 6z^5-15z^4+10z^3,&0<z<1,\\
 1,&z\geq1,
 \end{cases}
 \label{eq:smooth-order-profile}
\end{equation}
so the core $\rho\leq0.8$ is isotropic, the background $\rho\geq1.2$ is
fully ordered, and $S=1/2$ on the ellipse $\rho=1$. With cell axes vertical,
$\bm D/D_0=\operatorname{diag}(1+\chi S,1-\chi S)$, and rotating the axes to horizontal interchanges
the diagonal entries. We define the anisotropy ratio as $\chi=-D_2/D_0$. We use $\chi=0.6$, $D_0=0.025$, and $r=10$, so the isotropic
speed is $c_0=1$ and $\ell_f=\sqrt{D_0/r}=0.05b$. Lengths are in units of
$b$ and times in units of $b/c_0$.

\paragraph{Rays and focus.}
We launch rays normal to a plane source at $x=-3.4b$ and trace them
through the graded layer using Eq.~\eqref{eq:rays}. For the focusing orientation, write
$A=1+\chi S$ and $B=1-\chi S$, evaluated at $\rho=|x|/a$ on the axis. The
transverse variations $Y=\partial y/\partial y_0$ and
$K=\partial k_y/\partial y_0$ with respect to launch height $y_0$ obey
\begin{equation}
 \frac{dY}{dx}=\frac{B}{\sqrt A}K,\qquad
 \frac{dK}{dx}=-\frac{\chi S_{yy}}{2A^{3/2}}Y,
 \qquad Y(-3.4b)=1,\quad K(-3.4b)=0,
 \label{eq:smooth-paraxial}
\end{equation}
where $S_{yy}=S_\rho/(b^2\rho)$ on the axis. The first zero of $Y$ gives the
paraxial focus [line in Fig.~\ref{fig:caustics}(d)]. The circles show the results of tracing
rays from finite launch heights. For $\chi=0.6$ the focus lies at
$3.079b$ from the center. Transition widths $\delta=0.2$ and $0.6$ give
$3.070b$ and $3.062b$, so focusing persists across the range of transition widths tested. For the diverging orientation in Fig.~\ref{fig:caustics}(c),
rays launched within $0.2b$ of the axis diverge by up to $59^\circ$.

\paragraph{First arrivals.}
We trace rays from $|y_0|\leq1.2b$ to $x=1.68b$ and extend them as straight lines
through the uniform medium beyond. At each target, we identify all arriving
ray branches and retain the earliest arrival time. Refining
the launch grid from 2049 to 4097 rays changes the arrival times by less
than $2\times10^{-8}$. At $(3.25b,0)$ the earliest routes start at
$y_0=\pm1.074b$ and arrive at $t=5.761$, before the central ray at $5.835$.
The two off-axis rays have opposite transverse slowness, so the optical front forms
a corner on the axis although the order profile is smooth.

\paragraph{KPP comparison.}
The KPP grid has spacing $0.0125b$ on $[-4b,8b]\times[-5b,5b]$.
We set $u=1$ for $x<-3.4b$ initially and use forward-Euler steps
$\Delta t=0.8/(w_{\max}+r)$, where $w_{\max}$ is the largest sum of link
weights at a node. Figure~\ref{fig:caustics}(e) compares the optical and
KPP fronts when each reaches $x=3.25b$ on the axis, at $t=5.761$ and $6.220$,
respectively. We fit no parameters. The narrowest leading edge spans only 2.5 grid
intervals, and doubling the spacing changes absolute arrival times by up to
$0.22$. At the same axial position, the front shapes change by less than $0.002b$. The KPP front
reaches $x=3.25b$ $0.46\,b/c_0$ later than the optical front. Pulled fronts
approach their asymptotic planar speed slowly~\cite{Ebert2000},
and front curvature near the focus
introduces an additional delay. Comparing the fronts at the same axial
position removes this lag from Fig.~\ref{fig:caustics}(e).

\section{Reading alignment from arrival maps}

We infer cell orientation assuming full nematic order ($S=1$). The coefficient $D_2$ is the nematic diffusivity at full order.

\paragraph{One wave.}
We write $q=[c_{\mathrm{obs}}^{\,2}/(4r)-D_0]/D_2$ for the argument of the
arccosine in Eq.~\eqref{eq:inverse}, so that $\cos2(\varphi-\theta_\pm)=q$.
Equation~\eqref{eq:inverse} has a real solution only when
$2\sqrt{r(D_0-|D_2|)}\leq c_{\mathrm{obs}}\leq2\sqrt{r(D_0+|D_2|)}$. Within the allowed
range, the sensitivity of either candidate angle to the measured speed is
\begin{equation}
 \left|\frac{\partial\theta_\pm}{\partial c_{\mathrm{obs}}}\right|
 =\frac{c_{\mathrm{obs}}}{4r|D_2|\sqrt{1-q^2}},
\label{eq:single_wave_sensitivity}
\end{equation}
which diverges at the two principal speeds and as $D_2\to0$. To quantify the effect of finite
calibration errors, we invert the expression for front speed in uniform tissue with
$c_\perp/c_\parallel=2$ over front orientations spaced uniformly between the
cells' long and short axes. With $\pm5\%$ errors in $c_\parallel$, $c_\perp$,
or both, the median shift of the candidate angles is between $0.8^\circ$ and
$5.4^\circ$, and the 90th percentile is at most $14.1^\circ$. Underestimating
the fast speed or overestimating the slow one leaves up to 35\% of
orientations without a solution. Missing solutions can therefore indicate a calibration error.
Replacing the ratio by the earlier fit,
$D_\perp/D_\parallel\approx4.2$~\cite{Winterstrain2026}, shifts the
candidates by a median of $1.8^\circ$.

\paragraph{Local candidates and global solutions.}
Wherever $\theta$ and $\varphi$ are smooth, the reflected field
$2\varphi-\theta$ predicts the same local front speed as $\theta$, so local measurements
cannot distinguish the candidates. The source geometry, boundaries, and allowed textures
can restrict the choice across the tissue, but both candidates may remain possible. A plane front with normal along $x$ has
the same speed in uniform tissues with cell axes at $+30^\circ$ and
$-30^\circ$, and the same $y$-independent KPP solution $u(x,t)$ solves
Eq.~\eqref{eq:rd} in both on an infinite or periodic sheet. Even a measurement of the full
concentration field cannot distinguish the two orientations. Where the candidates
meet ($q=\pm1$), a continuous director can switch between the $+$ and $-$
labels. An axis known at one point therefore fixes the branch only on a
connected region where $\nabla T$ is continuous and nonzero and $|q|<1$.
Figure~\ref{fig:inverse} uses no known cell orientation as an anchor.

\paragraph{A second wave.}
A second arrival map, with front-normal angle $\varphi_2$ and value $q_2$
from Eq.~\eqref{eq:inverse}, provides another linear constraint on
$(\cos2\theta,\sin2\theta)$:
\begin{equation}
 \bm M
 \begin{pmatrix}\cos2\theta\\ \sin2\theta\end{pmatrix}
 =\begin{pmatrix}q_1\\q_2\end{pmatrix},\qquad
 \bm M=\begin{pmatrix}
  \cos2\varphi_1&\sin2\varphi_1\\
  \cos2\varphi_2&\sin2\varphi_2
 \end{pmatrix},\qquad
 \det\bm M=\sin2\Delta\varphi,
\label{eq:two_wave_linear}
\end{equation}
with $\Delta\varphi=\varphi_2-\varphi_1$. When the local normals are neither parallel nor perpendicular, the two maps determine at most one
director modulo $\pi$. Parallel or perpendicular normals give no independent information. For equal errors in $q_1$ and $q_2$,
\begin{equation}
 \operatorname{cond}_2\bm M
 =\sqrt{\frac{1+|\cos2\Delta\varphi|}{1-|\cos2\Delta\varphi|}},
\label{eq:two_wave_conditioning}
\end{equation}
which is smallest at $\Delta\varphi=45^\circ$. The two candidate orientations from the first wave give the following predictions for the second wave,
\begin{equation}
 q_{2,\pm}=q_1\cos2\Delta\varphi\pm\sqrt{1-q_1^2}\,\sin2\Delta\varphi,
\label{eq:second_wave_predictions}
\end{equation}
which differ most at $45^\circ$. In Fig.~\ref{fig:inverse}, we tilt the second activation boundary by $45^\circ$. Because fronts curve and refract, the local
separation of the normals varies across the tissue.

\paragraph{Unknown anisotropy and speed.}
The expression for squared front speed underlying Eq.~\eqref{eq:inverse} is linear in $(D_2\cos2\theta,D_2\sin2\theta)$:
$c_{\mathrm{obs}}^2/(4r)-D_0=D_2\cos2\theta\cos2\varphi+D_2\sin2\theta\sin2\varphi$.
With $D_0$ and $r$ calibrated and the sign of the anisotropy known, two independent angular constraints
determine both $D_2$ and $\theta$ for nonzero anisotropy. Without
calibration, $c_{\mathrm{obs}}^2/4$ is linear in the three unknowns $rD_0$,
$rD_2\cos2\theta$, and $rD_2\sin2\theta$, so three maps whose normals are
distinct modulo $180^\circ$ determine the local front speed in every direction. The sign of
$D_2$ identifies which principal axis lies along the cells. Seismic eikonal tomography uses the same approach to infer azimuthal anisotropy~\cite{Lin2009}. Figure~\ref{fig:inverse} keeps $D_0$, $D_2$, and
$r$ fixed.

\section{Inverse simulations (Fig.~\ref{fig:inverse})}

\paragraph{Textures and waves.}
We prescribe the director angles $\theta=\pi/4$ (uniform) and
$\theta=\pi/4+0.75\sin[\pi x/2+0.9\sin(\pi y/2)]+0.30\sin(\pi y)$
(bend distortion). Both use $S=1$, $D_0=0.025$, $D_2=-0.015$, and $r=10$, so
$c_0=1$, $c_\parallel=\sqrt{0.4}$, and $c_\perp=\sqrt{1.6}$. The sheet
$-8\leq x\leq6$, $-9\leq y\leq6$ has grid spacing $0.01$ and no-flux
boundaries. Figure~\ref{fig:inverse} shows $-3\leq x\leq3$, $-2\leq y<2$
(240,400 points). Each wave starts with $u=1$ on a half-plane, $x\leq-2.6$
for the first and $x+y\leq-4.2$ for the second, and $u=0$ elsewhere. The
contours labeled 0 in Fig.~\ref{fig:inverse} mark the initial activation boundaries. We discretize diffusion
with a nine-point operator with tensor coefficients at link midpoints, and
use time steps $\Delta t=0.8/(w_{\max}+r)$. We add Gaussian timing noise with
standard deviation $0.018$ to both arrival maps.

\paragraph{Local readout.}
Before cropping to the displayed window, we estimate arrival-time gradients
with moment-corrected Gaussian derivative filters of width $0.12$.
For each wave, we exclude points within a normal distance $0.8$ of the
initial boundary. The cutoff exceeds the diagonal reach of the filter
($0.68$). We retain a point only when $|\nabla T|>0.1$,
$0.12\,\|\nabla\nabla T\|_{\mathrm{F}}/|\nabla T|<0.3$, and $|q|\leq1$.
Out-of-range speeds are excluded rather than clipped. None of these tests
uses the prescribed texture. The first-wave pair is accepted at 80\% of
displayed points for uniform alignment and 67\% for the bend distortion,
where most rejections outside the startup region are speeds beyond the
calibrated range. At accepted points, the angular error of the candidate closer to the
prescribed axis has a median of $2.9^\circ$ and a 90th percentile of
$5.6^\circ$ for uniform alignment, and $4.3^\circ$ and $11.0^\circ$ for the
bend distortion.

\paragraph{Continuing the pair.}
Where the local estimate fails, we extend both candidate fields in Fig.~\ref{fig:inverse}(c,h)
using only the first wave. The quantities $(1/2)\arccos q$,
$\cos2\varphi$, and $\sin2\varphi$ are each extended by solving the discrete
Laplace equation with the accepted values as boundary data. We then
reconstruct both candidate axes without selecting a branch. Median errors at the
extended points are $8.6^\circ$ for uniform alignment and $19.7^\circ$ for the bend.

\paragraph{Two-wave reconstruction.}
We cover the displayed window with 121 nodes along $x$ and 81 along $y$ (spacing $0.05$). At each node we define
$z_p=2\theta_p$ and $\bm m_p=(\cos z_p,\sin z_p)$, with local residuals
$s_{ip}=(\cos2\varphi_{ip},\sin2\varphi_{ip})\cdot\bm m_p-q_{ip}$ for waves
$i=1,2$. For $N$ nodes we minimize
\begin{equation}
 \mathcal F(z)=\frac1N\sum_{p,i}w_{ip}\,\rho_\delta(s_{ip})
 +\frac{\ell_{\mathrm{s}}^{\,2}}N
 \left[\sum_{\langle p,q\rangle_x}\frac{1-\cos(z_p-z_q)}{h_x^2}
       +\sum_{\langle p,q\rangle_y}\frac{1-\cos(z_p-z_q)}{h_y^2}\right],
\label{eq:regularized_objective}
\end{equation}
with the pseudo-Huber loss $\rho_\delta(s)=\delta^2[\sqrt{1+(s/\delta)^2}-1]$,
$\delta=0.1$, and grid spacings $h_x$, $h_y$. The weight $w_{ip}$ is 1 where
wave $i$ passes the startup and gradient tests and 0 elsewhere. Unlike the local estimate, the joint fit does not require $|q|\leq1$. Because $1-\cos(z_p-z_q)=|\bm m_p-\bm m_q|^2/2$, the second
term penalizes changes in cell orientation over the smoothing length
$\ell_{\mathrm{s}}$. $D_0$, $D_2$, and $r$ stay fixed.

We select the smoothing length from
$\ell_{\mathrm{s}}\in\{0.025,0.05,0.1,0.2,0.4,0.8\}$ by reserving the same three squares in both maps for validation. We use squares
of half-width $0.25$, centered at $(-1.5,-0.75)$, $(0,0.75)$, and
$(1.5,-0.75)$, and exclude training data within half-width $1.21$ of each,
so training and validation points share no filtered noise. Minimizing
the mean loss for the normalized squared front speeds in the reserved squares gives $\ell_{\mathrm{s}}=0.1$ for
uniform alignment and $0.025$, the smallest value tested, for the bend
distortion. With the smoothing length fixed, we refit the director field using all available data. We minimize Eq.~\eqref{eq:regularized_objective} with L-BFGS-B
from four starts that do not use the prescribed texture (a relaxed
quadratic fit, the best constant axis, and their perpendicular
counterparts). We retain the fit with the lowest objective value. For the bend,
the perpendicular starts lead to higher values. We have not established
uniqueness. We interpolate the fitted $\bm m$ to the native grid and normalize it.

\paragraph{Validation.}
After fitting the model and fixing all parameters, we calculate the angular error at each point as
$e=\arccos|\hat{\bm n}_{\mathrm{recovered}}\cdot\hat{\bm n}_{\mathrm{prescribed}}|$,
expressed in degrees. This smaller angle lies between $0^\circ$ and
$90^\circ$, so reversing a nematic axis does not change the error. We compute percentiles
over all 240,400 displayed points, including points where only the smoothness
penalty determines the estimate. Median, 90th
percentile, and maximum errors are $2.82^\circ$, $5.43^\circ$, and $7.43^\circ$
for uniform alignment, and $4.08^\circ$, $11.36^\circ$, and $72.21^\circ$ for
the bend distortion. The largest bend errors lie in the startup regions,
where the median is $6.4^\circ$ and the 90th percentile $37.5^\circ$. Where
neither wave gives a usable measurement, the smoothness penalty determines the estimate, with
bend errors of $27.5^\circ$ (median) and $43.7^\circ$ (90th percentile).
Stronger smoothing increases the median error in the bend to $13.6^\circ$ at
$\ell_{\mathrm{s}}=0.2$. Pulled KPP fronts approach their planar speed slowly, with
a relative deficit of about $3/(4rT)$ at time $T$ after
triggering~\cite{Ebert2000}, about 3\% at $T=2.5$. Near the initial activation boundaries, the observed speeds therefore
fall below the calibrated speeds. Both test textures are smooth and free of defects. At a
defect core, where order vanishes, the assumption $S=1$ would not apply.

\paragraph{Numerical checks.}
The narrowest leading edge, $\sqrt{(D_0+D_2)/r}=0.032$, spans 3.2 grid
intervals. We have not established grid convergence. Moving each outer
boundary one unit farther from the displayed region (at spacing $0.02$) changes displayed first-wave
arrivals by at most $2.7\times10^{-3}$ and leaves second-wave arrivals
unchanged.


\end{document}